\documentclass[%
 reprint,
superscriptaddress,
 amsmath,amssymb,
 aps,
]{revtex4-2}

\usepackage{soul}
\usepackage{tikz}
\usetikzlibrary{shapes.geometric, arrows}
\usepackage{graphicx}
\usepackage{dcolumn}
\usepackage{bm}
\usepackage{hyperref}

\usepackage[version=4]{mhchem}
\usepackage{siunitx}
\usepackage{comment}
\usepackage{tabularx}
\usepackage{booktabs}
\usepackage[multiple]{footmisc}

\newcommand{\C}[1]{{\textcolor{black} {#1}}}

\tikzstyle{arrow} = [thick,->,>=stealth]

\tikzstyle{rounded_box} = [rectangle, rounded corners,
minimum width=2cm,
minimum height=1cm,
text centered,
text width=2cm,
draw=black,
fill=red!30]

\tikzstyle{box} = [rectangle,
minimum width=3.5cm,
minimum height=1cm,
text centered,
text width=3.5cm,
draw=black,
fill=blue!30]

\tikzstyle{result} = [ellipse,
minimum width=1.5cm,
minimum height=1cm,
text centered,
text width=1.5cm,
draw=black,
fill=green!30]

\usepackage{csquotes}
\usepackage{xcolor}

\begin{document}

\title{Do back-reaction forces matter for charge-carrier transport in halide perovskites?}

\author{Frederik Vonhoff}
\affiliation{%
 Physics Department, TUM School of Natural Sciences, Technical University of Munich, 85748 Garching, Germany
 }
\author{David R. Reichman}
\email{drr2103@columbia.edu}
\affiliation{%
Department of Chemistry, Columbia University, New York, New York 10027, USA
}
\author{David A. Egger}
\email{david.egger@tum.de}
\affiliation{%
 Physics Department, TUM School of Natural Sciences, Technical University of Munich, 85748 Garching, Germany
}%
\affiliation{%
 Atomistic Modeling Center, Munich Data Science Institute, Technical University of Munich, 85748 Garching, Germany
 }
\date{\today}

\begin{abstract}
Nonadiabatic charge-carrier dynamics in soft semiconductors involve back-reaction forces that the carriers exert on the lattice, yet large-scale atomistic transport simulations commonly neglect these forces.
Here, we assess their relevance for three-dimensional (3D) halide perovskites (HaPs), extending previous studies on organic semiconductors.
To this end, we parametrize a one-dimensional Holstein--Peierls model for methylammonium lead bromide, which allows us to compare the classical path approximation (CPA), Ehrenfest dynamics, and the mapping approach to surface hopping (MASH). 
Complementing the dynamical simulations, we introduce a back-reaction parameter as an inexpensive measure of self-trapping based on frozen lattice configurations, which places our HaP model couplings well inside the delocalization regime.
We find that all three methods yield similar transport properties, including the magnitude and temperature dependence of the mobility, with even closer agreement for dispersive phonons. The back-reaction has only a minor effect on transport, as revealed by comparing Ehrenfest dynamics with CPA, its back-reaction-free counterpart, and MASH with and without back-reaction.
Our results justify neglecting back-reaction forces in atomistic transport simulations with large-scale HaP models and provide a simple criterion to assess their relevance for other materials.
\end{abstract}

\maketitle

\section{\label{sec:level0}Introduction}

In soft semiconductors, charge carriers move through a thermally fluctuating lattice that can drive nonadiabatic transitions between electronic states, while the carriers can in turn exert back-reaction forces on the lattice \cite{Tully1990,CrespoOtero2018,Prezhdo2021}.
This mutual interplay can be relevant for charge transport in organic semiconductors \cite{Troisi2006,Fratini2016,Fratini2017,Troisi2007,Troisi2011,Fratini2020,Giannini2023,Stojanovic2024} and halide perovskites (HaPs) \cite{Mayers2018,Schilcher2023,Vonhoff2025,Lacroix2020} alike.
Yet, atomistic transport simulations frequently neglect the back-reaction force to reduce their computational cost, which is a known deficiency \cite{Wang2015,Runeson2024transport}.

Most of these simulations reach large supercells by relying on the classical path approximation (CPA), in which the lattice evolves independently of the carrier \cite{Ren2013,Akimov2013,Mayers2018,Ishii2019,Schilcher2023,Vonhoff2025}.
CPA thereby entirely neglects the back-reaction forces that the carrier exerts on the lattice, which violates detailed balance and overheats the carrier \cite{Wang2015,Runeson2024transport}.
In contrast, mixed quantum--classical methods beyond CPA explicitly include the back-reaction \cite{CrespoOtero2018,Prezhdo2021}, but their higher computational cost severely limits their use in first-principles-based transport simulations \cite{Wang2015}.
Among them, the prominent Ehrenfest method treats the back-reaction on a mean-field level and therefore suffers from a similar overheating as CPA \cite{Parandekar2005,Parandekar2006}.
Surface hopping methods approximately restore detailed balance, although they suffer from shortcomings of their own, such as the need for decoherence corrections \cite{Tully1990,Subotnik2016,Wang2016,Giannini2019}.
The recently developed mapping approach to surface hopping (MASH) resolves several of these problems \cite{Runeson2023} and has been applied to charge transport \cite{Runeson2024transport}. However, none of these mixed quantum--classical methods is uniformly superior, as a recent comparison with exact results for polaron spectral functions in the Holstein model found Ehrenfest dynamics to be more accurate than MASH in certain regimes \cite{Nguyen2025}.

The back-reaction is essential when the carrier distorts the lattice strongly enough to localize itself, forming a small polaron that moves by thermally activated hopping \cite{Holstein1959,Oberhofer2017,Franchini2021}. In this regime, machine-learned force fields now enable direct simulations of polaron hopping, including nonadiabatic effects \cite{Birschitzky2025,Ahart2026,Mangano2026}.
For the weak to intermediate coupling regime, where no small polaron forms, the importance of the back-reaction is unclear.
Studies on organic semiconductors found its influence on transport to be moderate to minor \cite{Wang2011,Fetherolf2020,Runeson2024transport,Mitric2025}, whereas others found it relevant \cite{Giannini2019}.
These results are difficult to generalize, because most of the studies either rely on Ehrenfest dynamics, which itself violates detailed balance, or are restricted to purely local or purely nonlocal couplings.
It remains open whether the back-reaction matters when both coupling types coexist and in materials beyond organic semiconductors.
Above all, no criterion predicts the relevance of back-reaction for a given material in advance, such that answering this question currently requires the costly simulations that CPA is meant to avoid.

Three-dimensional (3D) HaPs are a well-suited system to address these questions.
Like organic semiconductors, they exhibit pronounced dynamic disorder \cite{Mayers2018,Schilcher2023,Vonhoff2025,Lacroix2020}, and experiments rule out small-polaron formation and point to a moderate electron--phonon coupling \cite{Zhu2015,Miyata2017,Sendner2016,Wright2016}.
At the same time, local and nonlocal couplings coexist in HaPs, which is precisely the case left open by previous studies.
The answer is also essential to substantiate the agreement that CPA-based simulations of 3D HaPs achieve with experimental mobilities regarding magnitudes, temperature dependences, and chemical trends \cite{Mayers2018,Schilcher2023,Vonhoff2025}.

In this study, we compare CPA, Ehrenfest dynamics, and MASH in a one-dimensional Holstein--Peierls model parametrized for the representative 3D halide perovskite, methylammonium lead bromide (MAPbBr$_3$). {Since none of these methods can serve as an exact benchmark, we assess the importance of back-reaction in two complementary ways. First, we compare the predictions of the three methods. Second, we examine the effect of switching off back-reaction in both Ehrenfest dynamics and MASH. In Ehrenfest dynamics, this procedure recovers CPA.}
We find that the back-reaction plays only a minor role for HaP parameters  within both Ehrenfest dynamics and MASH, and that all three methods yield similar magnitudes and temperature dependences of the mobility despite their different treatment of detailed balance, especially when phonon dispersion is included.
The minor role of back-reaction can be anticipated from the relaxation energy compared with the thermal energy, which we introduce as an inexpensive, CPA-based measure for self-trapping that places HaPs well inside the delocalization regime.
These results justify large-scale CPA simulations of HaPs and provide a simple criterion to assess when such simulations fail in other materials.

\section{\label{sec:level1}Methods}

In the following, we first introduce the Holstein--Peierls model (Sec.~\ref{sec:model}) and the three mixed quantum--classical methods used in this work (Sec.~\ref{sec:mqc}). We then describe how the transport properties are evaluated within these methods (Sec.~\ref{sec:transport}) and how the parameters of HaPs are mapped onto the Holstein--Peierls model (Sec.~\ref{sec:params}).

\subsection{Holstein--Peierls Hamiltonian}
\label{sec:model}

We consider a single charge carrier in a 1D chain of $N$ sites with periodic boundary conditions, where each site is coupled to one vibrational coordinate $q_j$. The total Hamiltonian $H = H_\mathrm{el}(\mathbf{q}) + H_\mathrm{ph}(\mathbf{q},\mathbf{p})$ consists of an electronic and a lattice contribution.

The electronic part $H_\mathrm{el}(\mathbf{q})$ contains a nearest-neighbor transfer integral $J$ and two types of electron--phonon coupling. While the local Holstein coupling $\alpha_\mathrm{H}$ modifies the on-site energies, the nonlocal Peierls coupling $\alpha_\mathrm{P}$ modulates the transfer integrals through the compression of the bonds. Treating both couplings as linear perturbations of the bare electronic Hamiltonian, we obtain
\begin{equation}
\begin{split}
H_\mathrm{el} = &-\sum_j \left[J + \alpha_\mathrm{P}(q_{j+1}-q_j)\right]\left(|j\rangle\langle j+1| + \mathrm{h.c.}\right) \\
&- \alpha_\mathrm{H}\sum_j q_j\,|j\rangle\langle j| .
\end{split}
\label{eq:Hel}
\end{equation}

The lattice is described by a harmonic Hamiltonian in mass-weighted coordinates with optical modes of frequency $\omega_0$. Including a nearest-neighbor coupling of strength $t_\mathrm{ph}$ in both coordinates and momenta, it reads
\begin{equation}
H_\mathrm{ph} = \sum_j \frac{p_j^2}{2} + \frac{t_\mathrm{ph}}{\omega_0} p_j p_{j+1}
+ \frac{\omega_0^2 q_j^2}{2} + t_\mathrm{ph}\omega_0 q_j q_{j+1}  ,
\label{eq:Hph}
\end{equation}
which yields the exact dispersion $\omega(k) = \omega_0 + 2t_\mathrm{ph}\cos k$ with an optical phonon band of width $4|t_\mathrm{ph}|$ \cite{Bonca2021}. For $t_\mathrm{ph}=0$, the phonons reduce to dispersionless Einstein modes.

\subsection{Mixed quantum--classical dynamics}
\label{sec:mqc}

In mixed quantum--classical dynamics, the carrier is treated quantum mechanically, whereas the lattice is described classically. The electronic wavefunction can be expanded either in the site basis or in the adiabatic basis,
\begin{equation}
|\Psi(t)\rangle = \sum_j \Psi_j(t)\,|j\rangle = \sum_a c_a(t)\,|\psi_a(\mathbf{q})\rangle ,
\label{eq:Psi}
\end{equation}
where $H_\mathrm{el}(\mathbf{q})|\psi_a(\mathbf{q})\rangle = E_a(\mathbf{q})|\psi_a(\mathbf{q})\rangle$ defines the adiabatic eigenstates at the lattice configuration $\mathbf{q}$. The wavefunction evolves according to the time-dependent Schr\"odinger equation
\begin{equation}
i\hbar\,\partial_t|\Psi(t)\rangle = H_\mathrm{el}(\mathbf{q})|\Psi(t)\rangle .
\end{equation}
Assuming $H_\mathrm{el}$ to be constant within a short time step $\Delta t$, we propagate the carrier along a given lattice trajectory $\mathbf{q}(t)$ with the time-evolution operator
\begin{equation}
\hat{U}(t+\Delta t) = \exp\left[-\frac{i}{\hbar}H_\mathrm{el}(\mathbf{q})\,\Delta t\right]\,\hat{U}(t).
\end{equation}

The lattice, in turn, follows the classical equations of motion
\begin{equation}
\dot{q}_j = \frac{\partial H_\mathrm{ph}}{\partial p_j}, \qquad \dot{p}_j = F_{\mathrm{ph},j} + F_{\mathrm{back},j},
\end{equation}
with the phonon forces $F_{\mathrm{ph},j} = -\partial H_\mathrm{ph}/\partial q_j$. Here, the back-reaction force $F_{\mathrm{back},j}$ describes how the electronic system acts back on the lattice. This force is not uniquely defined in mixed quantum--classical dynamics. We therefore consider three algorithms that mainly differ in the level of complexity with which they evaluate the back-reaction force and enforce detailed balance.

In CPA, the back-reaction is neglected altogether, setting $F_{\mathrm{back},j}=0$. Consequently, the lattice moves on its bare potential energy surface, and the carrier merely responds to it. Because the lattice trajectory is independent of the carrier, CPA is the cheapest of the three methods.

In the Ehrenfest method, the back-reaction force
\begin{equation}
F_{\mathrm{back},j} = -\langle\Psi(t)|\partial H_\mathrm{el}/\partial q_j|\Psi(t)\rangle
\end{equation}
is given by the mean-field force of the full time-dependent wavefunction $|\Psi(t)\rangle$. Expanded in the adiabatic basis, each state contributes to this force according to its population $|c_a|^2$, complemented by cross terms that arise from the coherences between states. The lattice therefore responds to a population-weighted average over all electronic states, which constitutes the mean-field character of the Ehrenfest method. Ehrenfest dynamics reduces to CPA when this force is switched off since the electronic wavefunction is propagated in the same way in both methods.

In the multi-state version of MASH, the back-reaction force
\begin{equation}
F_{\mathrm{back},j} = -\langle\psi_a(\mathbf{q})|\partial H_\mathrm{el}/\partial q_j|\psi_a(\mathbf{q})\rangle = -\partial E_a(\mathbf{q})/\partial q_j
\end{equation}
is the Hellmann--Feynman force of a single active adiabatic state $|\psi_a\rangle$ \cite{Runeson2023}. This active state has to be determined and tracked throughout the entire simulation. Thus, MASH requires a more sophisticated treatment than CPA and Ehrenfest, which we describe below.

\subsubsection{Mapping approach to surface hopping (MASH)}

We employ the multi-state version of MASH \cite{Runeson2023} in the form adapted to charge transport \cite{Runeson2024transport} and summarize its main ingredients in the following.

Within MASH, the lattice moves on the potential energy surface $E_a(\mathbf{q})$ of the active state, which is defined as the adiabatic state with the largest population $a = \arg\max_b |c_b(t)|^2$ at time $t$. Once the population of another state $b$ exceeds that of $a$, the active state switches from $a$ to $b$. In contrast to fewest-switches surface hopping, these hops are fully deterministic, such that here neither random numbers nor decoherence corrections are required. To conserve the total energy at a hop, the lattice momentum is rescaled along the direction
\begin{equation}
\delta_j = \sum_l \mathrm{Re}\left[c_l^*\left(d^{j}_{la}c_a - d^{j}_{lb}c_b\right)\right]
\end{equation}
with the nonadiabatic couplings
\begin{equation}
d^{j}_{lb} = \frac{\langle\psi_l|\partial H_\mathrm{el}/\partial q_j|\psi_b\rangle}{E_b-E_l}.
\end{equation}
If the kinetic energy along $\boldsymbol{\delta}$ is smaller than $E_b - E_a$, the hop is frustrated. In this case, the active state remains $a$, and the momentum component along $\boldsymbol{\delta}$ is reversed, as if the trajectory were reflected at an energy barrier.

Using this scheme, we integrate the MASH equations of motion with a velocity-Verlet algorithm. At each time step, $H_\mathrm{el}(\mathbf{q})$ is diagonalized at the new geometry, the coefficients $c_a$ are rotated into the new adiabatic basis, and their phases are propagated exactly with $e^{-iE_a\Delta t/\hbar}$. Whenever the active state changes within a time step, we locate the crossing time by bisection and carry out the hop at this point.

To set up the initial conditions, we sample the lattice coordinates and momenta from the classical Boltzmann distribution of $H_\mathrm{ph}$ and draw an initial adiabatic state $a$ from the Boltzmann weights $e^{-\beta E_a}$ of $H_\mathrm{el}(\mathbf{q})$. In MASH, the electronic coefficients are initialized with focused initial conditions around $a$ so that the initial coefficients $c_b(0)$ have fixed magnitudes $|c_b(0)|^2$ and random phases \cite{Runeson2024exciton}. In CPA and Ehrenfest, the carrier instead starts in the pure eigenstate $|\Psi(0)\rangle = |\psi_a(\mathbf{q}(0))\rangle$ with $c_b(0) = \delta_{ab}$.

Since the lattice always moves on a single adiabatic surface and every hop conserves the total energy, the canonical distribution over adiabatic states and lattice configurations is approximately stationary in MASH. As a result, the carrier remains in thermal equilibrium with the lattice. In contrast, in CPA and Ehrenfest, the carrier continuously gains energy from the lattice and heats up towards the infinite-temperature limit, which manifests in an increase of the electronic energy.

In MASH, the wavefunction $|\Psi(t)\rangle$ evolves coherently without an explicit decoherence correction. Since each trajectory moves on the surface of its own active state, the lattice motion becomes correlated with the electronic state, and coherences between adiabatic states dephase over the ensemble. Together with the random initial phases and the active-state estimators, this procedure significantly reduces the over-coherence of the wavepacket. Moreover, electronic observables in MASH are not evaluated as plain expectation values of $|\Psi(t)\rangle$ but with estimators that weight the populations and coherences by the active state (see Sec.~\ref{sec:transport} for the velocity). CPA and Ehrenfest partly lack this decoherence mechanism, since the lattice does not respond to individual electronic states, either not at all in CPA or only to the mean field in Ehrenfest. Their wave packets therefore lose coherence only due to dephasing in the fluctuating lattice potential.

MASH thus avoids two known shortcomings of CPA and Ehrenfest, namely overheating and over-coherence. Nevertheless, MASH is an approximate method as well, and does not necessarily outperform Ehrenfest dynamics \cite{Nguyen2025}. Moreover, MASH comes at a higher computational cost, and requires a full diagonalization of $H_\mathrm{el}$ at every time step, which scales as $\mathcal{O}(N^3)$. CPA and Ehrenfest only require sparse matrix--vector products, which scale as $\mathcal{O}(N)$. This cubic scaling restricts MASH to comparatively small systems.

\subsection{Charge-carrier transport}
\label{sec:transport}

Following Kubo's linear-response theory \cite{Kubo1957}, we compute the symmetrized anticommutator velocity autocorrelation function
\begin{equation}
C(t) = \tfrac{1}{2}\left\langle\left\{\hat{v}(0),\hat{v}(t)\right\}\right\rangle = \mathrm{Re}\left\langle\hat{v}(0)\hat{v}(t)\right\rangle,
\label{eq:Csym}
\end{equation}
where the second equality holds because the velocity operator $\hat{v}$ is Hermitian. Integrating $C(t)$ over time yields the time-dependent diffusivity
\begin{equation}
D(t) = \int_0^t C(t')\,dt' ,
\label{eq:D}
\end{equation}
from which the mobility follows via the Einstein--Smoluchowski relation
\begin{equation}
\mu = \lim_{t\to\infty}eD(t)/(k_\mathrm{B}T) .
\label{eqn:EinsteinSmoluchowski}
\end{equation}
In practice, we evaluate Eq.~\eqref{eqn:EinsteinSmoluchowski} at the flat plateau of $D(t)$ where $D(t)$ remains constant.

The velocity operator
\begin{equation}
\hat{v} = \frac{ia}{\hbar}\sum_j \left[J + \alpha_\mathrm{P}(q_{j+1}-q_j)\right]\left(|j\rangle\langle j+1| - \mathrm{h.c.} \right)
\end{equation}
results from the commutator of $H_\mathrm{el}$ with the position operator $\hat{x} = a\sum_j j\,|j\rangle\langle j|$, where $a$ is the lattice constant. Due to the Peierls term, $\hat{v}$ depends on $\mathbf{q}$ and is therefore rebuilt along the trajectory.

For CPA and Ehrenfest, Eq.~\eqref{eq:Csym} reduces to
\begin{equation}
C_a(t) = \mathrm{Re}\,\langle\varphi_a(t)|\,\hat{v}(\mathbf{q}(t))\,|\Psi_a(t)\rangle
\label{eqn:C_a}
\end{equation}
for a trajectory starting in the adiabatic state $|\psi_a(0)\rangle$. Since the velocity operator enters Eq.~\eqref{eqn:C_a} in the Heisenberg picture, both the carrier wavefunction $|\Psi_a(t)\rangle = \hat{U}(t)|\psi_a(0)\rangle$ and the auxiliary wavefunction $|\varphi_a(t)\rangle = \hat{U}(t)\,\hat{v}(\mathbf{q}(0))|\psi_a(0)\rangle$ are propagated with the time-evolution operator $\hat{U}(t)$. Finally, the thermal average $C(t) = \langle C_a(t)\rangle$ is taken over Boltzmann-sampled lattice configurations and initial states $a$ with weights $e^{-\beta E_a}$.

In MASH, the velocity is evaluated with the estimator for off-diagonal observables,
\begin{equation}
    v(\mathbf{q},\mathbf{c}) = \frac{1}{\sqrt{2\Gamma_N}}\sum_{ab}\left[\Theta_{a}(\mathbf{c})+\Theta_{b}(\mathbf{c})\right] v_{ab}\, c_a^* c_b ,
\end{equation}
where $\mathbf{c}$ collects the adiabatic coefficients $c_a$ of Eq.~\eqref{eq:Psi}, $v_{ab} = \langle\psi_a|\hat{v}(\mathbf{q})|\psi_b\rangle$ are the matrix elements of the velocity operator in the adiabatic basis, and $\Theta_a(\mathbf{c})$ equals one if $a$ is the active state in $\mathbf{c}$ and zero otherwise. The constant
\begin{equation}
\Gamma_N = \frac{H_N}{N(N-1)} - \frac{H_N^2 + G_N}{(N+1)N(N-1)}
\end{equation}
with $H_N = \sum_{k=1}^N 1/k$ and $G_N = \sum_{k=1}^N 1/k^2$ normalizes the estimator for $N$ electronic states. Since MASH samples the equilibrium distribution, we additionally average $C(t) = \langle v(t_0)v(t_0+t)\rangle$ over time origins $t_0$ along each trajectory, significantly reducing the number of trajectories needed for averaging \cite{Runeson2024transport}.

Because MASH preserves the equilibrium distribution, the system can be equilibrated prior to the production run. To this end, we use a Langevin thermostat with critical damping, which ensures a fast equilibration.

\subsection{Model parameters for halide perovskites}
\label{sec:params}

To mimic HaPs in our simulations, we map them onto a 1D Holstein--Peierls chain, since MASH is computationally difficult for higher-dimensional models. In the following, we motivate our choice of parameters, using MAPbBr$_3$ as a prototypical HaP material.

For the lattice constant, we use the Pb--Pb distance $a = \qty{5.93}{\angstrom}$ of the pseudocubic MAPbBr$_3$ lattice at \qty{300}{\kelvin} \cite{Abia2022}. The phonon frequency $\hbar\omega_0 = \qty{18}{\milli\electronvolt}$ approximately corresponds to the longitudinal optical (LO) modes of the Pb--Br framework, which optical spectroscopy studies have identified as most relevant for electron--phonon coupling and charge-carrier transport \cite{Sendner2016,Wright2016}. The transfer integral $J = \qty{500}{\milli\electronvolt}$ approximately reproduces the MAPbBr$_3$ curvature of the band edge by tuning the effective mass $m^* = \hbar^2/(2Ja^2) \approx 0.22\,m_\mathrm{e}$ of the 1D band to experimentally determined values \cite{Galkowski2016,Sendner2016}.

The choice of the electron--phonon couplings is less straightforward. Here, we take advantage of the correspondence between thermal lattice fluctuations and dynamic disorder. With $\langle q_j^2\rangle = k_\mathrm{B}T/\omega_0^2$, the on-site energies and the transfer integrals fluctuate with the standard deviations
\begin{equation}
\Delta_\mathrm{H} = \frac{\alpha_\mathrm{H}\sqrt{k_\mathrm{B}T}}{\omega_0}, \qquad \Delta_\mathrm{P} = \frac{\alpha_\mathrm{P}\sqrt{2k_\mathrm{B}T}}{\omega_0},
\end{equation}
which connect the 1D model to the tight-binding (TB) description of HaPs.

Specifically, we choose the Holstein and Peierls couplings such that they reproduce the relative dynamic disorder of $\Delta_\mathrm{H}/J \approx 0.12$ and $\Delta_\mathrm{P}/J \approx 0.14$ that we extract from the standard deviation of the mean halide $p$-orbital on-site element and the mean $pp\sigma$ hopping parameter reported for the MAPbBr$_3$ TB model at \qty{300}{\kelvin} in Ref.~\cite{Vonhoff2025}. When mapping the 3D disorder onto the 1D chain, the Peierls disorder can be taken over directly, as it is a property of an individual bond. However, the on-site Holstein fluctuations in the 3D model arise from displacements in all three Cartesian directions, which add up in quadrature. Since the 1D chain only contains displacements along the chain direction, we reduce $\Delta_\mathrm{H}/J$ by a factor of $1/\sqrt{3}$ relative to the 3D value. Together with the relations above, these parameters yield $\alpha_\mathrm{H}/(\omega_0\sqrt{J}) = 0.31$ and $\alpha_\mathrm{P}/(\omega_0\sqrt{J}) = 0.44$, which we refer to as the HaP couplings in the following.

Unless stated otherwise, energies are given in units of $J$, times in units of $\hbar/J$, and lengths in units of the lattice constant $a$ throughout this work. The lattice is propagated with a time step of $\Delta t = 0.05\,\hbar/J$.

\section{\label{sec:level2}Results and discussion}

Based on the model and methods introduced in Sec.~\ref{sec:level1}, we first identify the coupling regime of HaPs and introduce the back-reaction parameter $\varepsilon$ as a simple measure of the relevance of back-reaction forces (Sec.~\ref{sec:regime}). We then compare the transport behavior obtained from CPA, Ehrenfest, and MASH for the HaP couplings derived in Sec.~\ref{sec:params} with each other and with experiments (Sec.~\ref{sec:temperature}). Finally, we investigate how a phonon dispersion affects the differences between the three methods (Sec.~\ref{sec:dispersion}).

\subsection{Transition from weak-coupling to self-trapping regime in Holstein--Peierls model}
\label{sec:regime}

\begin{figure}
\includegraphics[width=\columnwidth]{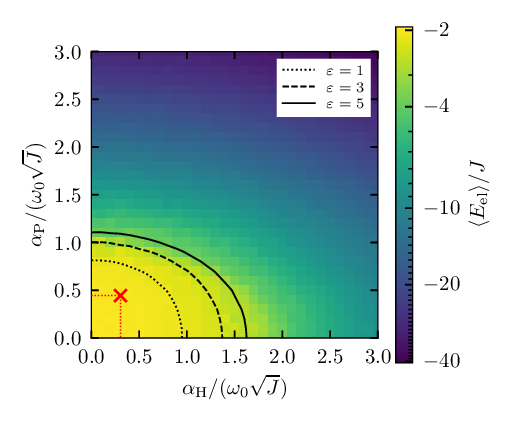}
\caption{Equilibrium electronic energy $\langle E_\mathrm{el}\rangle/J$ from MASH at \qty{300}{\kelvin} as a function of the Holstein and Peierls coupling strengths. The red cross marks the couplings extracted from the TB HaP model. The black curves are contour lines of the back-reaction parameter $\varepsilon = \langle E_\mathrm{rel}\rangle/k_\mathrm{B}T$, showing the different degrees of self-trapping.}
\label{fig:grid}
\end{figure}

To put the HaP parameters into context, we first map out the equilibrium electronic energy $\langle E_\mathrm{el}\rangle$ at \qty{300}{\kelvin} and $t_\mathrm{ph}=0$ as a function of the Holstein and Peierls coupling strengths. To this end, we perform MASH equilibration runs on a grid of $\alpha_\mathrm{H}/(\omega_0\sqrt{J})$ and $\alpha_\mathrm{P}/(\omega_0\sqrt{J})$ values (Fig.~\ref{fig:grid}).
Such a map can only be computed with a method that obeys detailed balance, which rules out Ehrenfest and CPA. Both methods continuously heat up the carrier and therefore cannot equilibrate it (see SM Fig.~S1) \cite{Runeson2024transport,Mitric2025}. Since the electronic energy already converges for short chains and few trajectories, we use chains of 100 sites and average over 10 trajectories.

For weak couplings, approximately corresponding to the yellow region in Fig.~\ref{fig:grid}, $\langle E_\mathrm{el}\rangle \approx -2J$ remains roughly at the value of a thermally populated, delocalized band. As either coupling increases, $\langle E_\mathrm{el}\rangle$ continuously drops to lower values. In this regime, we observe a few strongly distorted lattice sites, signaling the formation of a self-trapped small polaron, in which the carrier localizes and is stabilized by its own lattice distortion.

Both couplings drive self-trapping, particularly in combination. Self-trapping sets in at smaller $\alpha_\mathrm{P}$ as $\alpha_\mathrm{H}$ grows and vice versa, such that the transition region runs diagonally rather than along either axis. Of the two, the Peierls coupling is more effective in triggering self-trapping. Specifically, for pure Peierls or pure Holstein coupling, corresponding to the axes of Fig.~\ref{fig:grid}, the crossover from the weak-coupling to the self-trapping regime occurs at approximately $\alpha_\mathrm{P}/(\omega_0\sqrt{J}) \approx 1$ and $\alpha_\mathrm{H}/(\omega_0\sqrt{J}) \approx 1.5$, respectively.
This onset obtained for the Holstein-only case is consistent with Ref.~\cite{Kalosakas1998}. However, for the pure Holstein model, an exact, fully quantum-mechanical treatment yields no sharply defined self-trapping transition \cite{Gerlach1991}. 

In line with this finding, the onset found here should be understood as a crossover rather than a sharp transition.
The transition from weak coupling to self-trapping is also continuous in our simulations. Even within the yellow region, $\langle E_\mathrm{el}\rangle$ decreases slightly with increasing coupling, although the dynamics are mostly unaffected. An exact line marking the onset of self-trapping is therefore arbitrary to some extent.

Rather than defining such a line, we characterize the degree of self-trapping by the back-reaction parameter $\varepsilon = \langle E_\mathrm{rel}\rangle/k_\mathrm{B}T$, where $E_{\mathrm{rel}}$ denotes the relaxation energy. For an adiabatic state $|\psi_n\rangle$, the relaxation energy
\begin{equation}
E_{\mathrm{rel},n} = \tfrac{1}{2}\,(\mathbf{F}_\mathrm{back}^n)^T K^{-1}\mathbf{F}_\mathrm{back}^n
\label{eq:Erel}
\end{equation}
is the energy the lattice gains by relaxing around this fixed electronic state, where $F_{\mathrm{back},j}^n = -\partial E_n/\partial q_j$ is the back-reaction force that the state exerts on site $j$ and $K_{jj'} = \partial^2 H_\mathrm{ph}(\mathbf{q})/\partial q_j\partial q_{j'}$ is the stiffness matrix of the lattice, which includes the phonon dispersion \cite{Holstein1959,Marcus1985}. We obtain $\varepsilon$ by averaging $E_{\mathrm{rel},n}$ over Boltzmann-weighted eigenstates $n$ and uncoupled thermal lattice configurations, for example, sampled from a CPA trajectory.

Evaluated in this way, $\varepsilon$ is inexpensive to compute, as it only requires diagonalizations of frozen configurations rather than costly dynamics. However, strictly speaking, the relaxation energy would have to be computed self-consistently, since the lattice distortion changes the electronic state and hence the forces. Still, as a criterion for self-trapping, we find it sufficient to evaluate $E_\mathrm{rel}$ on the uncoupled lattice ensemble. Indeed, the contours $\varepsilon = 1, 3, 5$ in Fig.~\ref{fig:grid} closely follow the shape of the MASH energy map. Over the whole grid, $\langle E_\mathrm{el}\rangle$ is almost perfectly linearly correlated with $\varepsilon$, with a Pearson correlation coefficient of $r = -0.993$ (see SM Fig.~S2). Hence, $\varepsilon$ provides a quantitative measure of self-trapping and, owing to its simplicity, can also be used to quickly assess the coupling regime in more realistic models.

This empirical connection between $\varepsilon$ and self-trapping can also be substantiated statistically. In the absence of electron--phonon coupling with $\alpha_\mathrm{H} = \alpha_\mathrm{P} = 0$, the lattice samples the Gaussian distribution
\begin{equation}
\rho_0(\mathbf{q}) \propto e^{-\beta\mathbf{q}^TK\mathbf{q}/2}.
\end{equation}
With active electron--phonon coupling, the same Gaussian
\begin{equation}
\rho_n(\mathbf{q}) \propto e^{-\beta(\mathbf{q}-\mathbf{q}_n^*)^TK(\mathbf{q}-\mathbf{q}_n^*)/2}
\end{equation}
is shifted by the relaxed distortion $\mathbf{q}^*_n = K^{-1}\mathbf{F}^n_\mathrm{back}$, caused by the carrier in state $n$.
For a fixed electronic state $n$, the Kullback--Leibler divergence between both ensembles is exactly $D_\mathrm{KL}(\rho_n\|\rho_0) = E_{\mathrm{rel},n}/k_\mathrm{B}T$. In other words, the two distributions are separated by a Mahalanobis distance of $\sqrt{2E_{\mathrm{rel},n}/k_\mathrm{B}T}$ thermal standard deviations along $\mathbf{q}^*_n$. Hence, $\varepsilon$ measures how far the lattice distorted by electron--phonon coupling is from its undistorted counterpart, providing a reasonable estimate of how relevant self-trapping is for a given set of parameters. For $\varepsilon \ll 1$, the coupled lattice ensemble is statistically indistinguishable from the thermal one, and no significant self-trapping occurs. Conversely, for $\varepsilon \gg 1$, the two ensembles overlap significantly less, indicating significant self-trapping.

The red cross in Fig.~\ref{fig:grid} refers to the HaP couplings $\alpha_\mathrm{H}/(\omega_0\sqrt{J}) \approx 0.31$ and $\alpha_\mathrm{P}/(\omega_0\sqrt{J}) \approx 0.44$ extracted from the TB HaP model.
They lie well inside the delocalization regime, with $\varepsilon \approx 0.12$ far below the self-trapping regime. This finding is in line with experiments that rule out small-polaron self-trapping in defect-free 3D HaPs \cite{Zhu2015,Miyata2017,Sendner2016} and further suggests that self-trapping is absent in HaPs. Since the regime changes only little at other temperatures, the conclusion that the HaP parameters lie in the delocalization regime is robust.

\begin{figure}
\includegraphics[width=\columnwidth]{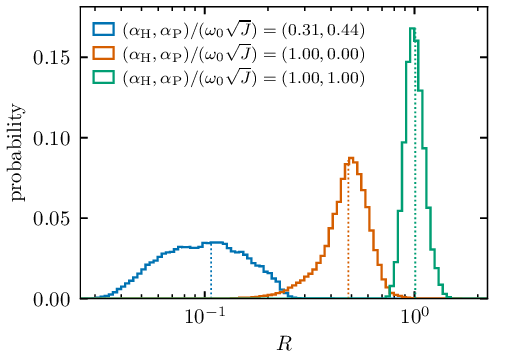}
\caption{Distribution of the carrier-weighted ratio of the back-reaction force to the bare lattice force $R$, sampled every $0.5\,\hbar/J$ along 20 MASH trajectories with 100 sites at \qty{300}{\kelvin}. Shown are the HaP couplings, a Holstein-only case close to self-trapping, and a self-trapped case with Holstein and Peierls coupling, all for $t_\mathrm{ph} = 0$. Dotted lines mark the mean values.}
\label{fig:force}

\end{figure}

Beyond quantifying self-trapping, $\varepsilon$ directly measures the relevance of the back-reaction forces, since by construction $E_{\mathrm{rel},n}$ in Eq.~\eqref{eq:Erel} is a quadratic form of $\mathbf{F}_\mathrm{back}^n$ weighted by the inverse lattice stiffness. Figure~\ref{fig:force} supports this connection by showing the distribution of the carrier-weighted ratio of the back-reaction force to the pure phonon force
\begin{equation}
R = \frac{\sum_j|\psi_{a,j}|^2|F_{\mathrm{back},j}|}{\sum_j|\psi_{a,j}|^2|F_{\mathrm{ph},j}|}
\label{eq:ratio}
\end{equation}
with $\psi_{a,j} = \langle j|\psi_a\rangle$ along MASH trajectories for different coupling strengths. The carrier weighting ensures that weakly occupied or empty sites are not overrepresented in the average, allowing for a clearer assessment of the back-reaction forces.

For couplings within and close to the self-trapping regime, namely Holstein coupling only with $\alpha_\mathrm{H}/(\omega_0\sqrt{J}) = 1$ and combined Holstein and Peierls coupling with both values equal to 1, the back-reaction is comparable to the lattice force and cannot be neglected. The back-reaction forces are large for two reasons. First, the strong couplings increase the forces, and second, the carrier localizes into a self-trapped polaron, which concentrates the force on a few sites. In this regime, the back-reaction forces are essential to capture the correct dynamics, such that CPA and Ehrenfest simulations usually fail there.
For the HaP couplings, the back-reaction forces are small compared to the lattice forces. While this ratio suggests that CPA and Ehrenfest are not ruled out, it remains to be quantified how close they come to MASH, which we analyze in the next section.

\subsection{Method comparison for transport behavior with halide perovskite couplings}
\label{sec:temperature}

\begin{figure}
\includegraphics[width=\columnwidth]{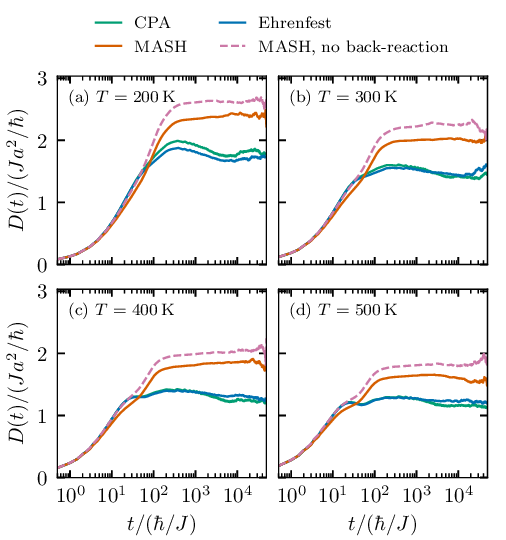}
\caption{Time-dependent diffusivity $D(t)$ from CPA, Ehrenfest, and MASH at (a) \qty{200}{\kelvin}, (b) \qty{300}{\kelvin}, (c) \qty{400}{\kelvin}, and (d) \qty{500}{\kelvin}. CPA is obtained with $t_\mathrm{ph}/\omega_0 = 10^{-3}$. MASH without the back-reaction force is additionally shown as dashed lines.}
\label{fig:sweepT}
\end{figure}

Having established that the HaP couplings lie in the delocalization regime, we now compare the three methods for HaP parameters at temperatures ranging from \qtyrange{200}{500}{\kelvin}, shown in Fig.~\ref{fig:sweepT}. To reach converged results, we use \num{100000} trajectories with chains of 500 sites for CPA and Ehrenfest, and 5000 trajectories with chains of 150 sites for MASH (see SM Fig.~S3 for convergence tests). 
The faster convergence of MASH with system size and number of trajectories is consistent with Ref.~\cite{Runeson2024transport}.
Prior to the production run, the MASH simulations are equilibrated for \num{20000} steps. The CPA results are obtained with a tiny phonon dispersion of $t_\mathrm{ph}/\omega_0 = 10^{-3}$, which only minimally affects the transport but keeps the results converged up to the longest simulation times (see SM Fig.~S3).

In all three methods, the diffusivity $D(t)$ exhibits the same sequence of transport regimes. At short times $t \lesssim 10\,\hbar/J$, the motion is ballistic and the curves coincide. Near $t \sim 10^2\,\hbar/J$, a crossover to diffusive transport follows, where $D(t)$ settles into a well-defined plateau that determines the mobility. The plateau height decreases with increasing temperature in all methods, as expected for HaPs \cite{Yi2016,Wei2017,Mahapatra2023,Schilcher2023,Doerflinger2025}.

The methods differ mainly in the height of the plateau. MASH yields the highest values at all temperatures, whereas CPA and Ehrenfest lie below and close to each other, with the largest difference of about a factor of 1.5. This overall agreement is consistent with the small back-reaction forces found for the HaP couplings in the previous section (see Fig.~\ref{fig:force}). In particular, since CPA is Ehrenfest dynamics without back-reaction, the close agreement between the two shows that the back-reaction has little effect within the Ehrenfest framework.

To assess the role of the back-reaction within MASH as well, we also run MASH with the back-reaction forces switched off, shown as dashed curves in Fig.~\ref{fig:sweepT}. 
Apart from artificially setting $F_{\mathrm{back},j}=0$ throughout, this variant follows the MASH algorithm exactly, including its hopping protocol with momentum rescaling for the electronic subsystem, which thereby preserves detailed balance.
Thus, MASH without back-reaction keeps the electronic subsystem thermal, as in full MASH (see SM Fig.~S1). The resulting diffusivity remains close to that of full MASH, confirming that the back-reaction forces are not essential for the transport behavior. The slightly higher mobility of MASH without back-reaction likely arises because the back-reaction introduces some additional disorder into the lattice, inducing more scattering of the charge carrier.
 
Since neglecting the back-reaction even increases the MASH diffusivity and further shifts it away from CPA, the remaining difference between MASH and CPA or Ehrenfest must originate from another source  than the back-reaction. A likely explanation for the difference lies in detailed balance, which CPA and Ehrenfest violate but MASH fulfills, even without back-reaction. In both MASH variants, $\langle E_\mathrm{el}\rangle$ stays at its thermal value throughout the run. In CPA and Ehrenfest, it rises towards the infinite-temperature limit, which is a known behavior of these methods (see SM Fig.~S1) \cite{Runeson2024transport,Mitric2025}. 

Because this drift is slow compared to the time scale on which the plateau forms, the deviation from thermal equilibrium is likely modest at the plateau, consistent with the moderate differences between the methods \cite{Mitric2025}. At all temperatures, the time in which the carrier would gain an energy of $k_\mathrm{B}T$ at its heating rate during plateau formation exceeds the plateau formation time, by a factor of about 3 or higher. Which of the methods comes closest to the exact quantum dynamics cannot be decided without a quantum benchmark, which is beyond the scope of this work. However, for the question addressed here, the decisive observations are that the spread between the methods is small and that the back-reaction plays a minor role within each of them.

\begin{figure}
\includegraphics[width=\columnwidth]{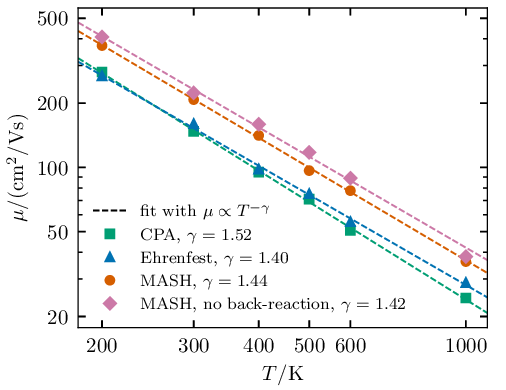}
\caption{Mobility $\mu$ as a function of temperature from CPA, Ehrenfest, MASH, and MASH without back-reaction. Dashed lines are power-law fits $\mu \propto T^{-\gamma}$.}
\label{fig:mobT}
\end{figure}

To compare with experiments, we extract the mobility $\mu(T)$ from the plateau values of the diffusivities in Fig.~\ref{fig:sweepT} and from additional simulations at \qty{600}{\kelvin} and \qty{1000}{\kelvin}. The resulting mobilities, shown in Fig.~\ref{fig:mobT}, fall within the experimentally measured range \cite{Herz2017,Capitaine2021,Doerflinger2025}. As for the diffusivities, the mobilities of the methods differ by at most a factor of about 1.5, which is smaller than the spread of experimentally reported values \cite{Herz2017,Capitaine2021}. 

All methods, including MASH without back-reaction, follow a band-like power law, $\mu \propto T^{-\gamma}$, with similar exponents of approximately $\gamma = 1.5$. The exponents differ by about 0.1 among the methods, and the curves are nearly parallel on a log--log scale. Thus, consistent with the diffusivities discussed above, the choice of method does not change the qualitative temperature dependence. Despite our simplified 1D model with a single phonon mode, these exponents are close to the experimentally observed range \cite{Yi2016,Wei2017,Mahapatra2023,Doerflinger2025}.

Since our model captures the transport regime of HaPs reasonably well, we expect these findings to transfer to more realistic charge-carrier transport simulations of HaPs. Hence, for interpreting experiments in this parameter regime, CPA already captures the key experimental fingerprints, namely the temperature exponent and the magnitude of the mobility, despite its shortcomings.

\subsection{Phonon dispersion improves method agreement for halide perovskite couplings}
\label{sec:dispersion}

\begin{figure}
\includegraphics[width=\columnwidth]{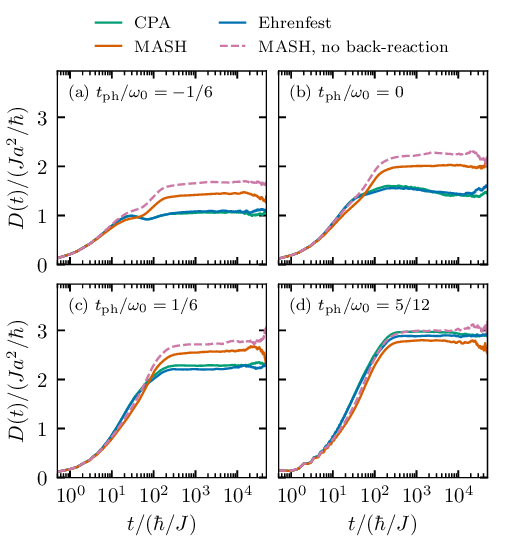}
\caption{Time-dependent diffusivity $D(t)$ from CPA, Ehrenfest, and MASH at \qty{300}{\kelvin} for the phonon dispersions (a) $t_\mathrm{ph}/\omega_0 = -1/6$, (b) $t_\mathrm{ph}/\omega_0 =0$, (c) $t_\mathrm{ph}/\omega_0 =1/6$, and (d) $t_\mathrm{ph}/\omega_0 =5/12$. CPA in (b) is obtained with $t_\mathrm{ph}/\omega_0 = 10^{-3}$. Dashed lines show MASH without the back-reaction force.}
\label{fig:tph}
\end{figure}

So far, we have considered dispersionless Einstein phonons, although first-principles phonon band structure in HaPs reveals a slightly dispersive LO mode with a finite bandwidth \cite{Leguy2016,Zacharias2026,Maeng2020}. To model how this dispersion affects the transport behavior, we vary the phonon dispersion $t_\mathrm{ph}$ at \qty{300}{\kelvin} in Fig.~\ref{fig:tph}, using the same number of trajectories, chain lengths, and equilibration settings as in Fig.~\ref{fig:sweepT}. 
Although realistic LO phonon bandwidth translates to comparatively small values of $t_\mathrm{ph}/\omega_0$, we extend the parameter sweep values approaching the upper limit of $t_\mathrm{ph}/\omega_0 = 0.5$ to uncover the influence of phonon dispersion on transport.
Since these simulations with $t_\mathrm{ph} \neq 0$ remain sufficiently far from the self-trapping regime, we keep the initial conditions and all other parameters except $t_\mathrm{ph}$ unchanged.

While the three methods show the same qualitative behavior as in Fig.~\ref{fig:sweepT}, $t_\mathrm{ph}$ significantly influences the transport. In all methods, $t_\mathrm{ph} > 0$ enhances transport, whereas $t_\mathrm{ph} < 0$ suppresses it, consistent with Ref.~\cite{Bonca2021}.
This sign dependence likely originates from the localization of the carrier. With dispersion, the phonon frequency depends on the wavelength of the mode via $\omega(k) = \omega_0 + 2t_\mathrm{ph}\cos k$. For $t_\mathrm{ph} > 0$, long-wavelength modes with $k \approx 0$ are shifted to higher frequencies, whereas short-wavelength modes with $k \approx \pi$ are shifted to lower frequencies. For $t_\mathrm{ph} < 0$, the roles are reversed. Since the thermal amplitude of a classical mode decreases with its frequency, a positive $t_\mathrm{ph}$ reduces the long-wavelength lattice fluctuations and enhances the short-wavelength ones, and vice versa.

At \qty{300}{\kelvin}, a thermal carrier is delocalized over several sites and is mainly backscattered by smooth, long-range disorder, whereas short-range, alternating disorder largely averages out over its extent. Thus, a positive $t_\mathrm{ph}$ suppresses precisely the disorder component that limits transport, while the additional short-range fluctuations remain largely ineffective, such that the carrier becomes less localized. Conversely, for $t_\mathrm{ph} < 0$, the long-range modes soften, the effective disorder grows strongly, and the carrier localizes more, which suppresses transport.

As in Fig.~\ref{fig:sweepT}, the diffusivities of the three methods agree also well in shape for $t_\mathrm{ph} \neq 0$, with CPA and Ehrenfest being almost identical and MASH differing roughly by a constant factor. As for $t_\mathrm{ph}=0$, switching off the back-reaction slightly increases the MASH diffusivity for all dispersions.
Furthermore, the mobilities of the methods move closer together with increasing $|t_\mathrm{ph}|$, which cannot be traced back to the back-reaction forces alone. As shown in SM Fig.~S4, the back-reaction forces become slightly smaller for positive and slightly larger for negative $t_\mathrm{ph}$, due to the different effects on localization discussed above. For $t_\mathrm{ph} > 0$, the carrier is less localized, which reduces the back-reaction, and vice versa for $t_\mathrm{ph} < 0$. While the reduced back-reaction for $t_\mathrm{ph} > 0$ would be consistent with the closer agreement of the methods, the methods also move closer together for $t_\mathrm{ph} < 0$, although here the back-reaction is larger. Given this inconsistency and the fact that the changes themselves are rather small, the back-reaction forces alone cannot explain the improved agreement as $|t_\mathrm{ph}|$ increases.

Detailed balance offers no explanation for the improved agreement either, as it is still violated. Independent of $t_\mathrm{ph}$, CPA and Ehrenfest keep overheating, and their electronic energy rises steadily (see SM Fig.~S1). With phonon dispersion, this heating time likewise remains at least about twice as long as the plateau formation time, without a systematic trend that would explain the improved agreement. Another prominent shortcoming of CPA and Ehrenfest is their overcoherence. With a finite dispersion, the sites no longer share a single frequency and drift out of phase, which dephases the carrier wavefunction. Such a natural decrease in coherence between electronic states might bring the methods closer together. Consistently, MASH without back-reaction, which differs from CPA mainly in its treatment of detailed balance and decoherence, coincides with CPA for $t_\mathrm{ph}/\omega_0 = 5/12$, such that the small remaining difference between MASH and CPA there stems from the back-reaction.

The LO phonon dispersion in HaPs suggests $|t_\mathrm{ph}| > 0$ for more realistic simulations since the dispersion is not flat in MAPbBr$_3$ \cite{Leguy2016,Zacharias2026,Maeng2020}.
Thus, the agreement between the methods becomes even more robust, which further supports the use of CPA for large-scale transport simulations of HaPs.

\section{\label{sec:level3}Conclusions}

In summary, this work investigated how relevant back-reaction forces are for charge-carrier transport in HaPs. Mapping the representative HaP, MAPbBr$_3$, onto a 1D Holstein--Peierls chain, we compared CPA, Ehrenfest dynamics, and MASH, which treat back-reaction forces on different levels of approximation. We found that the HaP couplings lie well inside the delocalization regime, far away from self-trapping. Since the transition to self-trapping is continuous, we introduced the back-reaction parameter $\varepsilon$, which quantifies the degree of self-trapping and thus the need for an accurate treatment of the back-reaction. Requiring only diagonalizations of frozen lattice configurations, $\varepsilon$ can be evaluated with little effort and can also be applied to other materials and to more realistic simulations.

For the HaP couplings, all three methods yield the same qualitative transport behavior, and the mobilities differ by at most a factor of about 1.5, even though CPA and Ehrenfest overheat the carrier. The close agreement between CPA and Ehrenfest dynamics, which differ only in the back-reaction, as well as between MASH with and without back-reaction, shows that the back-reaction changes the transport only slightly. Hence, the different methods are close enough to each other that any of them is likely sufficient in this regime. In particular, CPA reproduces the key experimental fingerprints of HaPs, namely the magnitude and the power-law temperature dependence of the mobility. Furthermore, a phonon dispersion, as present in HaPs, enhances or suppresses transport depending on its sign but brings the three methods even closer together.

Altogether, the present study demonstrates that back-reaction forces play only a minor role for charge-carrier transport in HaPs, such that CPA is sufficient for large-scale transport simulations of these materials. This justifies the use of CPA in first-principles-based dynamic disorder models and motivates the use of $\varepsilon$ to assess the validity of CPA for other material families.

\begin{acknowledgments}

Funding provided by Germany's Excellence Strategy – EXC 2089/1-390776260, \C{the Deutsche Forschungsgemeinschaft (DFG) via SPP2196 Priority Program (Project-ID: 424709454)}, and by the Studienstiftung des Deutschen Volkes, are gratefully acknowledged. The authors further acknowledge the Gauss Centre for Supercomputing e.V. for funding this project by providing computing time through the John von Neumann Institute for Computing on the GCS Supercomputer JUWELS at Jülich Supercomputing Centre.

\section*{Data availability}

The data that support the findings of this study are available in the Zenodo repository \cite{data_zenodo}.

\end{acknowledgments}

\bibliographystyle{aipnum4-1}
\bibliography{reference}

\end{document}